\documentclass[pdflatex,sn-apa]{sn-jnl}

\usepackage{graphicx}%
\usepackage{multirow}%
\usepackage{amsmath,amssymb,amsfonts}%
\usepackage{amsthm}%
\usepackage{mathrsfs}%
\usepackage[title]{appendix}%
\usepackage{xcolor}%
\usepackage{textcomp}%
\usepackage{manyfoot}%
\usepackage{booktabs}%
\usepackage{algorithm}%
\usepackage{algorithmicx}%
\usepackage{algpseudocode}%
\usepackage{listings}%
\usepackage{pdfpages}
\usepackage{booktabs}  
\usepackage{longtable} 

\usepackage{colortbl} 
\definecolor{darkgray}{gray}{0.6}
\definecolor{midgray}{gray}{0.75}
\definecolor{lightgray}{gray}{0.9} 

\theoremstyle{thmstyleone}%
\theoremstyle{thmstyletwo}%

\theoremstyle{thmstylethree}%

\definecolor{mypink}{HTML}{D81B60}  
\definecolor{myblue}{HTML}{1E88E5}

\begin{document}

\title{From Population Patterns to Individual Insights: Predicting and Interpreting School Withdrawal with Machine Learning}


 \author[1]{\fnm{Kunhao} \sur{Yuan}} \equalcont{These authors contributed equally to this work.}

 \author*[2]{\fnm{Ping} \sur{Song}}\email{songpingsam@163.com} 
 \equalcont{These authors contributed equally to this work.}

 \author[3]{\fnm{Minglong} \sur{Cheng}}
 \equalcont{These authors contributed equally to this work.}

 \author[4]{\fnm{Chenglan} \sur{Xue}}

 \author[4]{\fnm{Jiao} \sur{Zheng}}

 \author[4]{\fnm{Liang} \sur{Chen}}

 \author[5]{\fnm{Shuyang} \sur{Mao}}

 \affil[1]{\orgdiv{Institute for Neuroscience and Cardiovascular Research}, \orgname{The University of Edinburgh}, \orgaddress{\city{Edinburgh}, \country{United Kingdom}}}

 \affil*[2]{\orgdiv{West China Hospital}, \orgname{Sichuan University}, \city{Chengdu}, \state{Sichuan}, \country{China}}

 \affil[3]{\orgdiv{Department of Forensic Medicine, Faculty of Basic Medical Sciences}, \orgname{Chongqing Medical University}, \city{Chongqing}, \country{China}}

 \affil[4]{\orgdiv{Sichuan Forensic Expertise Center in Southwest China}, \city{Chengdu}, \state{Sichuan}, \country{China}}

 \affil[5]{\orgdiv{School of Psychology}, \orgname{University of Sussex}, \city{Brighton}, \country{United Kingdom}}


\abstract{Timely evaluation of school withdrawal and reentry for students with psychological distress remains a major clinical challenge, as current practice often lacks scalability and inter-rater consistency. To address this, we developed a machine learning framework that uses multidimensional psychological data to provide a standardized and personalized understanding of current schooling status, uniquely integrating predictive modeling with a novel Kernel Density Estimation (KDE) method for interpretability. In nested cross-validation, the models showed moderate discrimination across age groups. The parsimonious top-10-feature models performed broadly comparably to their full-feature counterparts, with some positive but non-uniform paired differences, supporting their potential for more efficient structured review. Our cross-sectional analysis revealed associative heterogeneity across age groups, with diminished self-evaluation more prominent among children and indicators of emotional distress more prominent among adults—suggesting that psychological profiles are multifaceted, not uniform. Importantly, our interpretation method provides individual-level feature deviation scores against reference distributions, offering a standardized feature-level evaluation that existing approaches often lack. This framework presents an evaluation system combining feature efficiency with our deviation scoring, serving as a data-driven tool to support structured and targeted clinical review.}

\keywords{School Withdrawal, Machine Learning, Computational Psychology, Interpretable AI}

\maketitle
\section{Introduction}\label{sec1}
School attendance problems (SAP) represent a complex clinical challenge, affecting roughly one-fifth of children and adolescents globally and carrying severe consequences for their academic and personal development~\citep{department2025pupil, cypmhc2024notinschool, john2022schoolabsence, ansari2019schoolabsence}. Yet, current clinical practice for identifying students at risk of withdrawal and assessing reentry readiness faces significant challenges. Although the psychological assessments themselves are standardized, their interpretation often relies on individual clinical judgment, leading to challenges in scalability and inter-rater consistency~\citep{eklund2009screening, splett2020teachervariance}. This process is frequently initiated by referrals from non-specialists, like teachers, whose ability to detect latent risk factors can vary~\citep{splett2018teacherrecognition, gunawardena2024teachers}. Even specialized tools designed for clinicians, such as the interRAI ChYMH~\citep{stewart2017chymh}, are often too resource-intensive for the widespread, scalable screening that is required~\citep{stewart2019resourceintensity}. {These challenges motivate transparent, reproducible analyses that can complement contextual
assessment} while also strengthening coordination across families, schools, and healthcare.

In contrast, a machine learning (ML) approach can excel at leveraging such complex psychological, behavioral, and social data to identify patterns and support decision-making~\citep{naturemed2022mlmentalhealth}. However, prior ML applications have largely predicted school dropout from administrative data, failing to integrate the rich, multidimensional psychological features proximal to mental-health-related withdrawal and subsequent reentry after possible recovery~\citep{psyridou2024dropoutprediction, marcolino2025moodleml, kruger2023explainabledropout}.  To address this gap, we developed a predictive framework that leverages comprehensive psychological data collected between 2022 and 2025---including mental health status, self-concept, coping strategies, family dynamics and social support---from a large group of Chinese students across different educational stages. Participants were stratified into three age groups (cut-offs at 16 and 18 years) based on pragmatic considerations of developmental trends and psychological scale applicability, rather than on strict developmental classifications. {Our approach complements established post-hoc explanation methods such as SHAP (Shapley Additive Explanations)~\citep{NIPS2017shap}. Whereas SHAP characterizes how features contribute to a fitted model's prediction, we introduce a Kernel Density Estimation (KDE)-based framework~\citep{chen2017kdetutorial} that positions an individual's observed psychological scores relative to empirically estimated withdrawal- and reentry-conditioned reference distributions. This provides an additional cohort-referenced perspective for structured interpretation.}

This study presents an interpretable machine-learning framework integrating age-stratified {current schooling status prediction}, model-based feature attribution, and cohort-referenced profile description. The KDE-derived deviation scores provide an individualized summary of how observed feature values relate to the reference distributions. {The framework is intended to support, rather than replace, contextual review by clinicians, schools, students, and families.}

\begin{figure}[thb!]
  \centering
  \includegraphics[width=\linewidth]{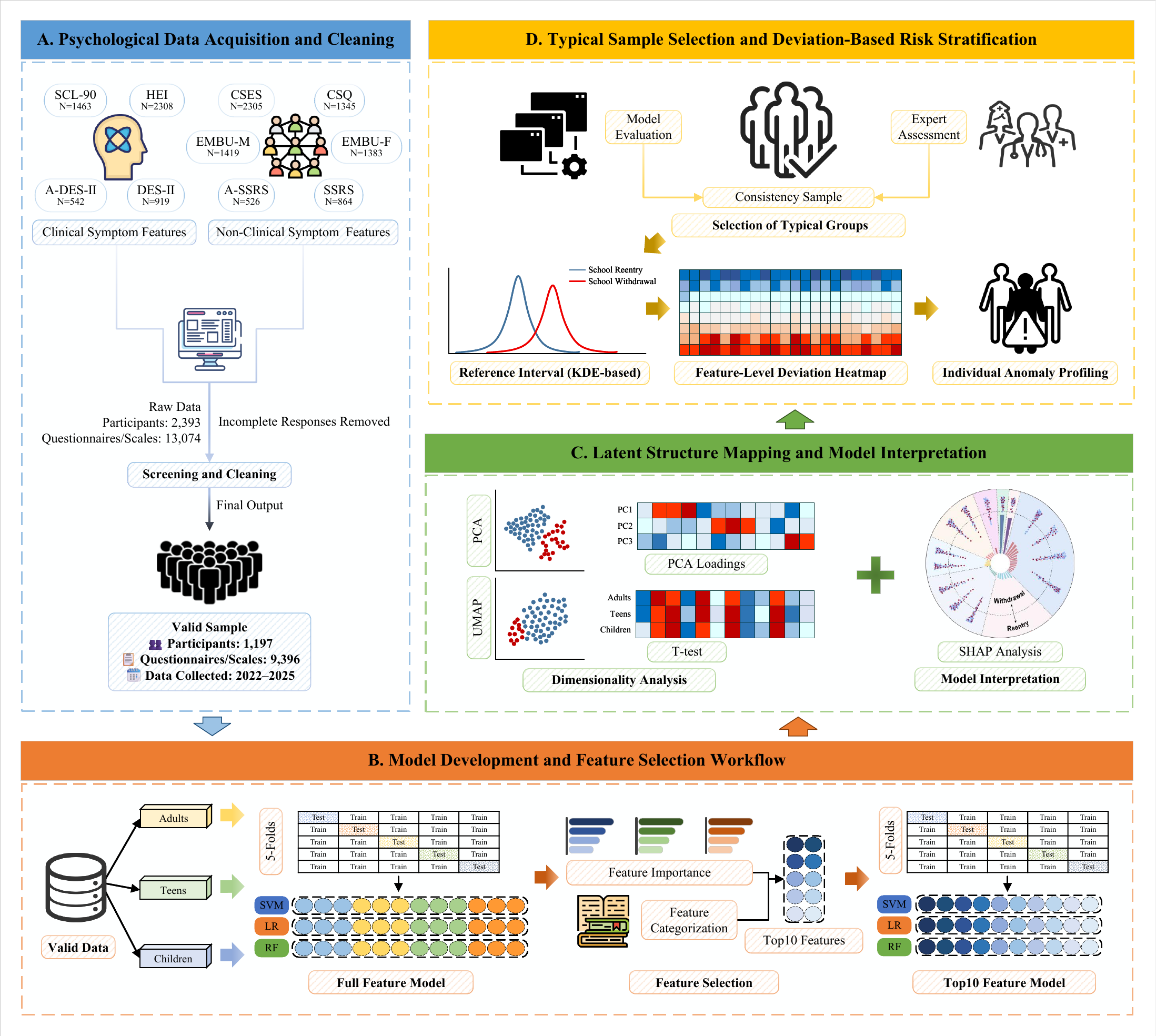} 
  \setlength{\abovecaptionskip}{0pt}
  \setlength{\belowcaptionskip}{-10pt}
  \caption{The Multi-Scale Machine Learning Framework for classifying current withdrawal versus reentry status and describing questionnaire-derived psychological profiles. Panel A summarizes data acquisition and preprocessing across multiple psychological scales. Panel B details age-stratified model training and feature selection. Panel C presents dimensionality reduction and model interpretation, and Panel D classifies current withdrawal versus reentry status and describes questionnaire-derived psychological profiles.}

  \label{Fig1}
  \end{figure}

Our analytical strategy moves from age-stratified status classification to model
attribution and cohort-referenced description, as illustrated in our framework (Fig.~\ref{Fig1}). Our analysis began by identifying the most influential predictive factors for distinct age groups (children, n=180; teens, n=217; adults, n=800) and then utilized SHAP (Shapley Additive Explanations) to understand the direction and magnitude of their influence. To visualize the global structure of these psychological profiles, we used UMAP and PCA to explore patterns across the withdrawal and reentry groups. To help bridge the gap between these population-level patterns and individual clinical applications, we introduced an approach to identify potential feature-level anomalies for each student, aiming to provide {standardized and cohort-referenced} insights to complement clinical judgment.

\section{Results}\label{result}
\subsection{Current schooling status prediction}
We classified current withdrawal versus reentry status using logistic regression (LR), random forest (RF), and support vector machine (SVM) models. Table~\ref{tab:perf} summarizes pooled out-of-fold predictions from repeated nested cross-validation (5 folds $\times$ 10 repeats), including withdrawal-specific performance, overall discrimination, and probability calibration. {Detailed 95\% intervals for these measures are provided in Supplementary Table 7.} Across age groups, the models demonstrated moderate discriminatory ability, indicating that the psychological measures contained meaningful information about current withdrawal versus reentry status. However, the observed performance does not support their use as stand-alone screening tools or as a basis for individual clinical decisions. Rather, the findings support their potential as decision-support tools that could contribute to a more streamlined and structured assessment process.

Top-10 models achieved higher AUROC point estimates than full-feature models across all nine age-group and algorithm configurations (Table \ref{tab:paired}). Paired participant bootstrap 95\% confidence intervals for the AUROC difference (Top-10 minus Full) excluded zero for adult LR (0.016 [0.003, 0.030]) and all teenage configurations (LR: 0.032 [0.012, 0.054]; RF: 0.023 [0.006, 0.043]; SVM: 0.033 [0.011, 0.054]), while spanning zero for adult RF/SVM and all child models. These exploratory findings indicate that the Top-10 models preserve key discriminatory information while substantially improving parsimony and clinical interpretability. Crucially, intervals containing zero reflect inconclusive differences rather than confirmed equivalence, and the selected features represent context-dependent predictors rather than an exhaustive or causally primary set.

\begin{table*}[htb!]
\caption{Pooled repeated nested-CV performance for withdrawal versus reentry class. Each participant contributes the mean of ten repeated outer-test probabilities. Values are pooled internal out-of-fold estimates for \(p(\mathrm{reentry})\). BA is balanced accuracy; Sens. and Spec. are withdrawal sensitivity and specificity; Brier assesses $p(\mathrm{reentry})$. Bold AUROC estimates mark the largest observed AUROC within each age group, without establishing statistical superiority.}
\label{tab:perf}
\centering

\resizebox{\textwidth}{!}{%
\begin{tabular}{lrrrrrrr}
\toprule
Group-Model-Features & Accuracy & BA & Sens. & Spec. & AUROC & PR-AUC & Brier\\
\midrule
Adults-LR-Full & 0.891 & 0.680 & 0.377 & 0.984 & 0.782 & 0.597 & 0.090\\
Adults-LR-Top-10 & 0.899 & 0.708 & 0.434 & 0.982 & \textbf{0.798} & 0.616 & 0.087\\
Adults-RF-Full & 0.889 & 0.682 & 0.385 & 0.979 & 0.778 & 0.572 & 0.091\\
Adults-RF-Top-10 & 0.893 & 0.695 & 0.410 & 0.979 & 0.797 & 0.598 & 0.088\\
Adults-SVM-Full & 0.879 & 0.653 & 0.328 & 0.978 & 0.771 & 0.526 & 0.096\\
Adults-SVM-Top-10 & 0.895 & 0.710 & 0.443 & 0.976 & 0.792 & 0.571 & 0.089\\
\midrule
Teens-LR-Full & 0.733 & 0.649 & 0.426 & 0.872 & 0.756 & 0.569 & 0.177\\
Teens-LR-Top-10 & 0.765 & 0.693 & 0.500 & 0.886 & \textbf{0.788} & 0.624 & 0.166\\
Teens-RF-Full & 0.760 & 0.682 & 0.471 & 0.893 & 0.749 & 0.556 & 0.174\\
Teens-RF-Top-10 & 0.774 & 0.696 & 0.485 & 0.906 & 0.772 & 0.588 & 0.171\\
Teens-SVM-Full & 0.756 & 0.690 & 0.515 & 0.866 & 0.741 & 0.549 & 0.176\\
Teens-SVM-Top-10 & 0.783 & 0.730 & 0.588 & 0.872 & 0.775 & 0.604 & 0.168\\
\midrule
Children-LR-Full & 0.711 & 0.639 & 0.397 & 0.880 & 0.782 & 0.614 & 0.184\\
Children-LR-Top-10 & 0.694 & 0.629 & 0.413 & 0.846 & \textbf{0.790} & 0.627 & 0.181\\
Children-RF-Full & 0.694 & 0.629 & 0.413 & 0.846 & 0.738 & 0.544 & 0.193\\
Children-RF-Top-10 & 0.694 & 0.633 & 0.429 & 0.838 & 0.744 & 0.565 & 0.192\\
Children-SVM-Full & 0.683 & 0.625 & 0.429 & 0.821 & 0.742 & 0.531 & 0.192\\
Children-SVM-Top-10 & 0.656 & 0.596 & 0.397 & 0.795 & 0.750 & 0.536 & 0.190\\
\bottomrule
\end{tabular}%
}
\end{table*}

\begin{table*}[htb!]
\caption{Paired Full--Top-10 comparisons of withdrawal AUROC. Differences are Top-10 minus Full; brackets are percentile 95\% intervals from 2000 participant bootstrap resamples, retaining both predictions from each participant together. Positive values favor Top-10; an interval containing zero does not establish equivalence.}
\label{tab:paired}
\centering
\begin{tabular}{llrr}
\toprule
Age group & Model & $\Delta$AUROC & 95\% interval\\
\midrule
Adults & LR & 0.016 & [0.003, 0.030]\\
Adults & RF & 0.020 & [-0.003, 0.045]\\
Adults & SVM & 0.021 & [-0.007, 0.047]\\
Teens & LR & 0.032 & [0.012, 0.054]\\
Teens & RF & 0.023 & [0.006, 0.043]\\
Teens & SVM & 0.033 & [0.011, 0.054]\\
Children & LR & 0.008 & [-0.004, 0.020]\\
Children & RF & 0.007 & [-0.010, 0.025]\\
Children & SVM & 0.008 & [-0.011, 0.027]\\
\bottomrule\end{tabular}\end{table*}

\begin{figure*}[htb!]
\centering
\includegraphics[width=0.8\linewidth]{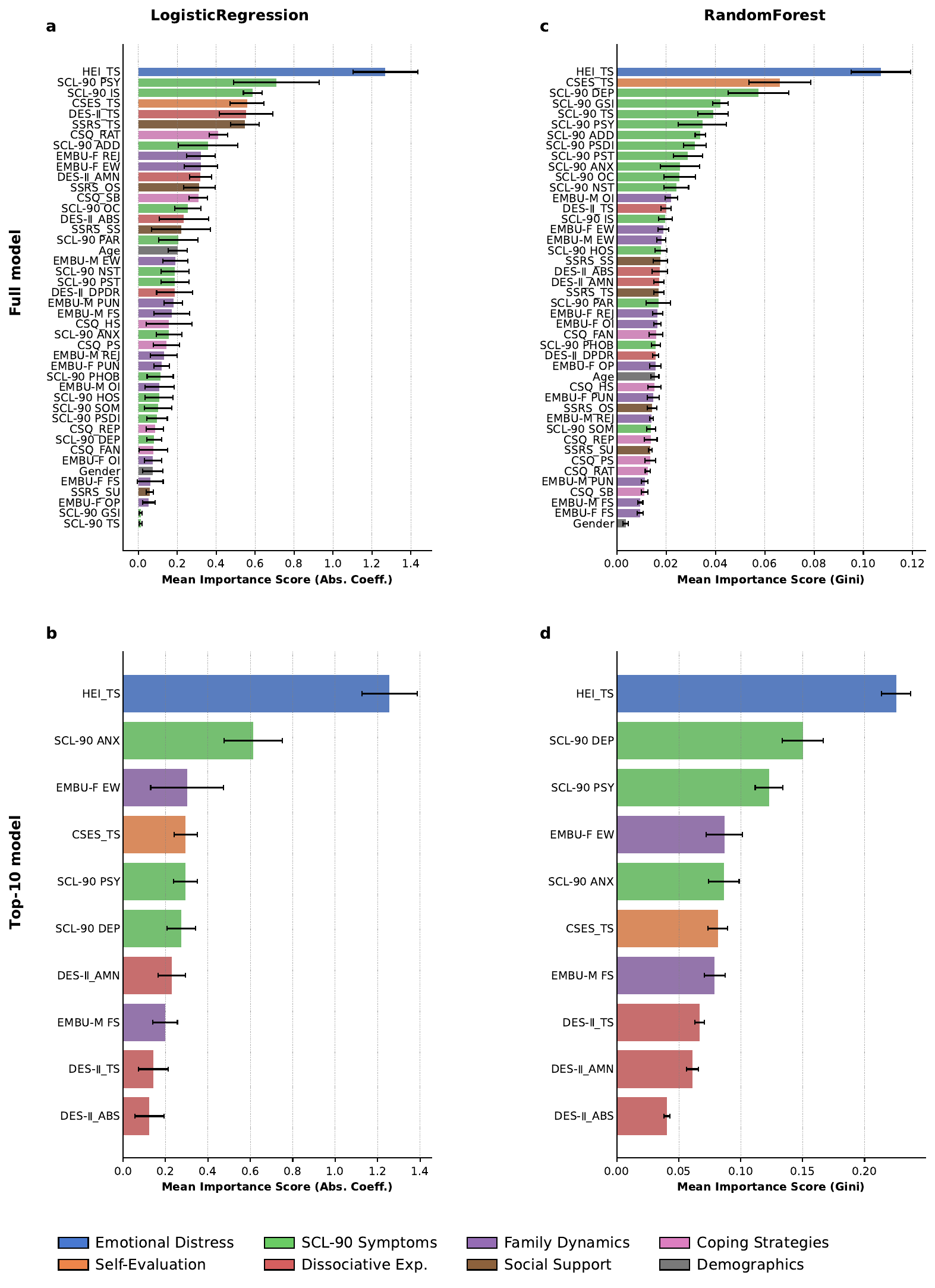}
\setlength{\abovecaptionskip}{0pt}
\setlength{\belowcaptionskip}{-10pt}
\caption{Feature importance for the adult group. The feature importance of different psychological indicators for predicting school withdrawal status was calculated using two machine learning models. Subplots a-b. Feature importance derived from a Logistic Regression model, represented by the absolute value of the model coefficients. Subplots c-d. Importance scores from a Random Forest model, calculated as the Gini importance. The analysis was performed on both the full feature set (a, c) and the Top-10 model using only the top-10 most impactful features (b, d). Bars are colored according to their conceptual category, revealing the dominance of emotional distress, self-evaluation, and dissociative experiences as key predictors across both models. (Full definitions for feature abbreviations can be found in the Supplementary Material).}
\label{Fig2}
\end{figure*}

\begin{figure*}[htb!]
\centering
\includegraphics[width=0.8\linewidth]{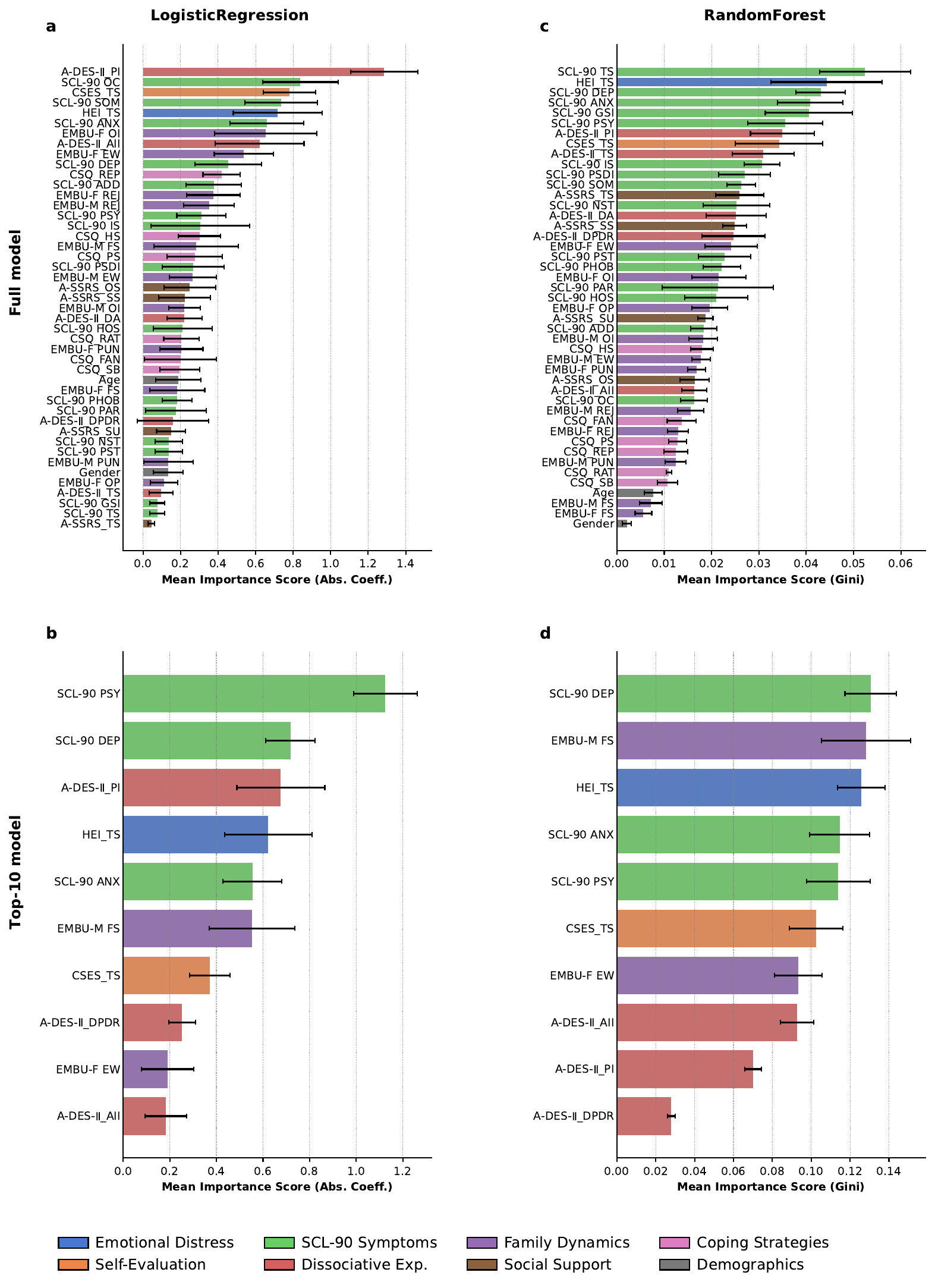}
\setlength{\abovecaptionskip}{0pt}
\setlength{\belowcaptionskip}{-10pt}
\caption{Feature importance for the teenager group. The bar charts display absolute
coefficients for Logistic Regression and feature importance for Random Forest models.}

\label{Fig3}
\end{figure*}

\begin{figure*}[htb!]
\centering
\includegraphics[width=0.9\linewidth]{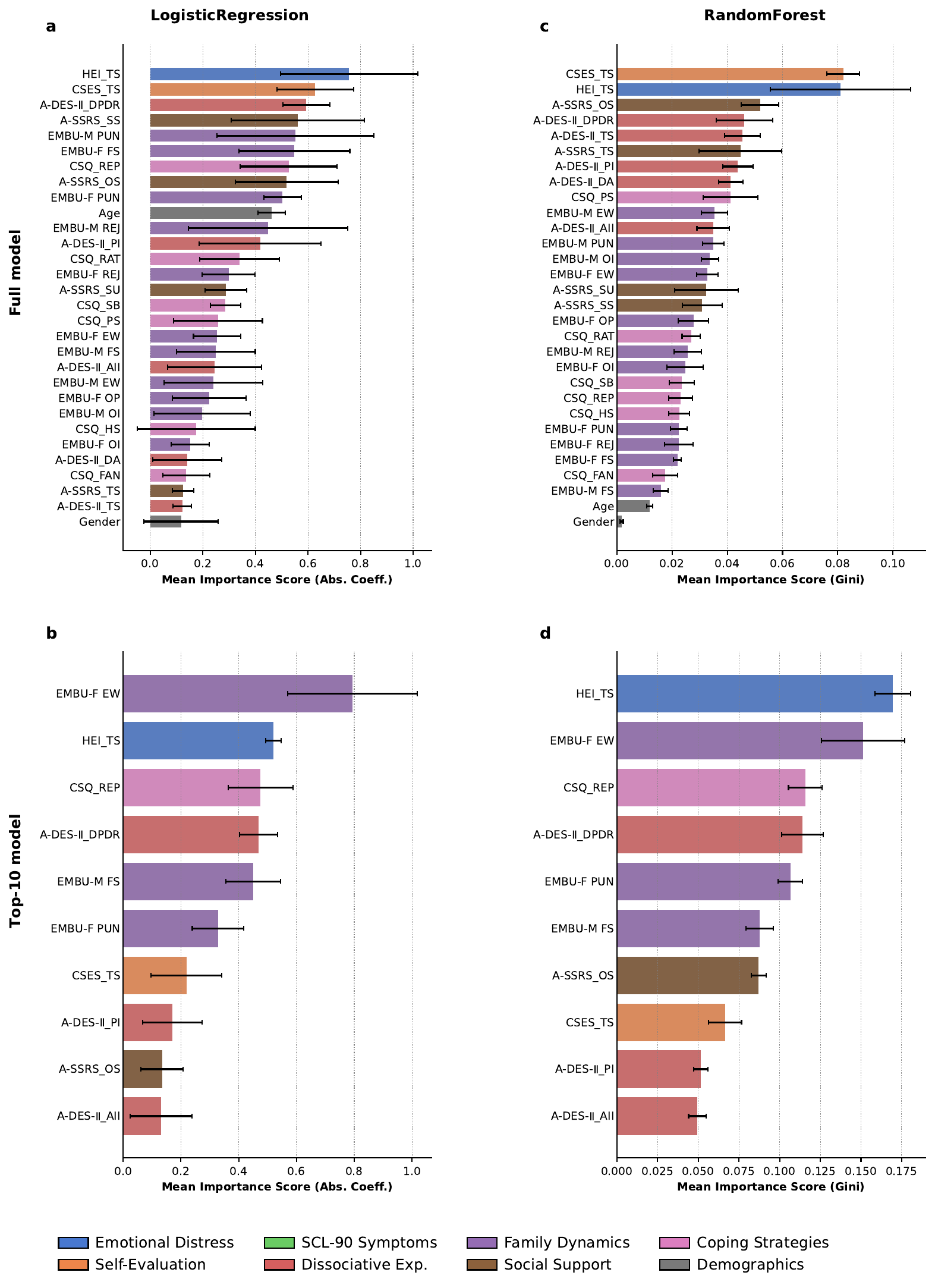}
\setlength{\abovecaptionskip}{0pt}
\setlength{\belowcaptionskip}{-10pt}
\caption{Feature importance for the child group. The bar charts display absolute
coefficients for Logistic Regression and feature importance for Random Forest models.}

\label{Fig4}
\end{figure*}

\subsection{Age-stratified heterogeneity in key predictors of school withdrawal}
Our analysis reveals that the predictive contribution of a factor to current school withdrawal versus reentry status varies across age groups and depends on its interplay with other variables. While broad measures such as the Symptom Checklist (SCL-90) show variable importance across models (Fig.~\ref{Fig2}a--d), a deeper age-stratified analysis reveals distinct core indicator profiles for each group.

For adult students, the predictive signal was relatively concentrated around a cluster of emotional-distress measures. The Huaxi Emotional-distress Index (HEI\_TS) was among the most prominent predictors, together with measures related to depression, anxiety, self-evaluation, and hopelessness (Fig.~\ref{Fig2}).  This consistency {highlights associated domains that may warrant particular attention in further clinical assessment}. In stark contrast, the signal of withdrawal for younger individuals (teenagers and children) was more multifaceted. In teenagers, the model-derived profile was distributed across a broader set of psychological and contextual domains, including dissociative experiences (A-DES-II\_PI), family measures (EMBU-M FS and EMBU-F EW), self-evaluation (CSES\_TS), and emotional-distress indicators (SCL-90 DEP, SCL-90 ANX, and HEI\_TS) (Fig.~\ref{Fig3}).
 
 The predictive profile for children was distinct from those observed in the older groups. Given the clinical inapplicability of the SCL-90 scale~\citep{derogatis1976scl90mmpi} for this age group, the child models necessarily derived their predictive information from a different constellation of features. Within this measurement context, father's emotional warmth (EMBU-F EW) emerged as the most prominent predictor, followed by emotional distress (HEI), dissociative symptoms (A-DES-II), and diminished self-evaluation (CSES\_TS) (Fig.~\ref{Fig4}). HEI may partly capture emotional-distress information that was not represented by the SCL-90 dimensions in the child assessment battery. The child AUROC point estimates ranged from 0.738 to 0.790 (Table~\ref{tab:perf}). This indicates discrimination of current status within the child cohort, without establishing performance equivalence across ages. Given differences in sample size, class composition, and available instruments, comparisons across age groups remain purely descriptive.

Across the three age groups, several psychological domains recurred with differing model-derived importance. Family measures, including perceived paternal emotional warmth and rejection (EMBU-F EW and EMBU-F REJ), appeared prominently in several fitted models, although their relative importance varied across age groups, feature sets, and model families (Figs.~\ref{Fig2}--\ref{Fig4}). These associations highlight the relevance of perceived family relationships to the multivariable profiles linked to current schooling status, but they do not establish that paternal measures are causally more important than maternal measures.

Dissociation-related features also appeared across multiple age-stratified models, suggesting that dissociative experiences may be a relevant domain for further psychological investigation. However, the cross-sectional data cannot determine whether such experiences persist within individuals over time or arise from early trauma or emotion-regulation difficulties. Social-support measures were particularly prominent in some child models, with related but less consistent patterns in teenagers and adults (Fig.~\ref{Fig2}a, c; Fig.~\ref{Fig3}a, c; Fig.~\ref{Fig4}a, c).

\begin{figure*}[thb!]
\centering
\includegraphics[width=\linewidth]{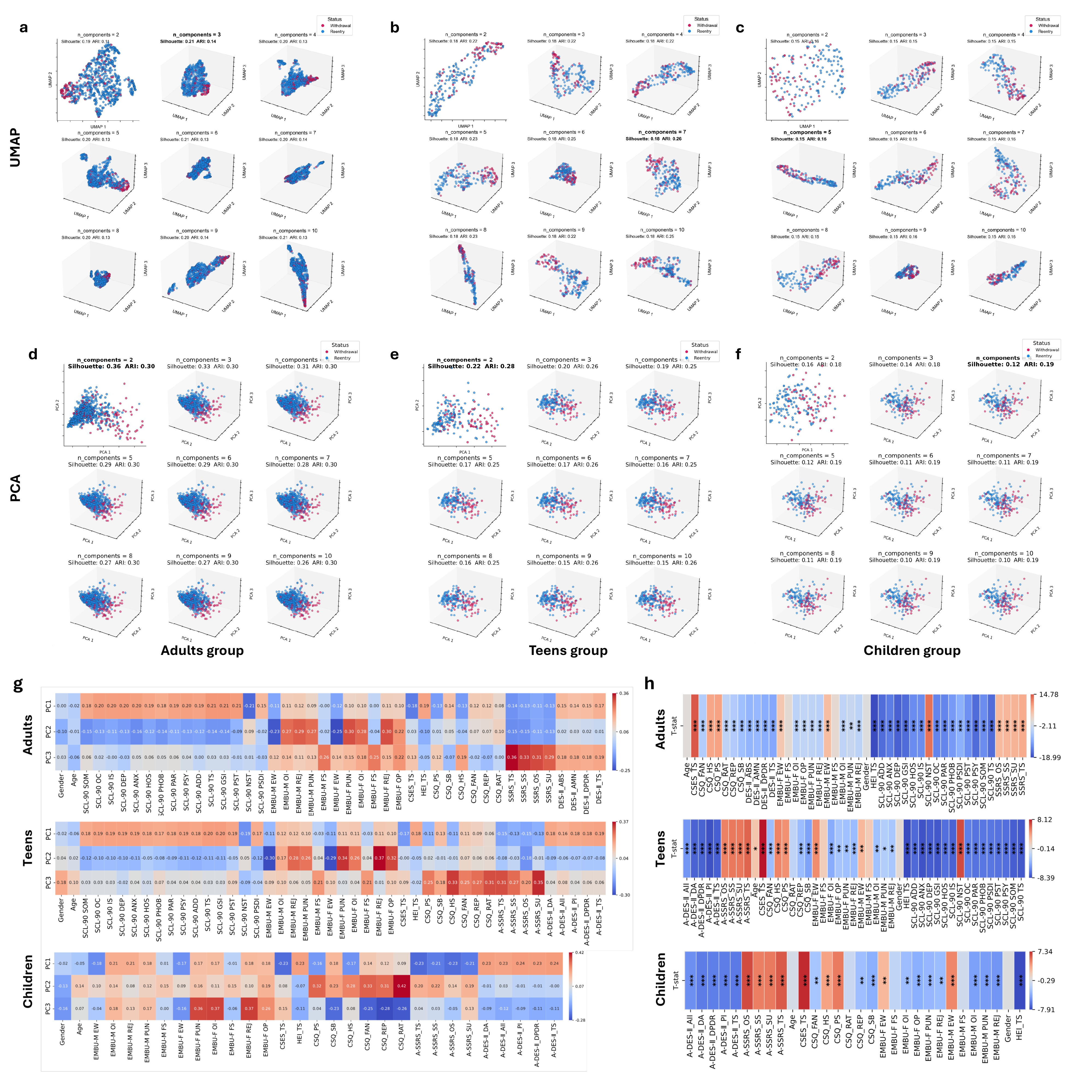}\\
\setlength{\abovecaptionskip}{0pt}
\setlength{\belowcaptionskip}{-10pt}
\caption{Visualization of feature reduction using UMAP~\citep{mcinnes2018umap} and PCA~\citep{pearson1901pca}. \textbf{a-f.} Subplots are arranged from left to right, top to bottom, and show results with the number of reduced features ranging from 2 to 10. Top left corner of each subplot shows the Silhouette score (higher the better) and the adjusted rand index (ARI; higher the better). \textcolor{mypink}{Pink} and \textcolor{myblue}{blue} dots represent participants in the withdrawal and reentry groups respectively. \textbf{g.} Principal components contribution; \textbf{h.} Welch independent-samples t-test for individual feature.}

\label{Fig5}
\end{figure*}

Finally, our model-based approach identified multivariable associations that were not apparent from simpler marginal comparisons. For example, the Welch independent-samples t-test between the withdrawal and reentry groups showed no significant marginal differences for factors such as parental favoritism (EMBU M/F FS) (Fig.~\ref{Fig5}h), whereas these variables were repeatedly selected by the predictive models. This discrepancy indicates that evaluating features in isolation may overlook information that emerges conditionally through their joint relationships with other psychological measures. These model-derived patterns should therefore be interpreted as multivariable predictive associations rather than causal effects.

\subsection{Exploratory structure and model attribution}
Beyond identifying key predictors, our analysis reveals an underlying covariance structure within the high-dimensional data. Principal Component Analysis (PCA)~\citep{pearson1901pca} loadings showed patterns broadly aligned with dimensions such as family dynamics (EMBU), mental health status (SCL and HEI), self-evaluation (CSES) and social support (SSRS) (Fig.~\ref{Fig5}g). This suggests that the covariance structure of the data can be interpreted along several psychologically meaningful dimensions, offering a descriptive basis for distinguishing between student profiles.

This structure becomes clearer when contrasting linear and non-linear dimensionality reduction. While PCA projections show consistent linear spacing, the variations captured in the UMAP~\citep{mcinnes2018umap} visualizations point toward a more complex, non-linear structure in the multivariable psychological data (Fig.~\ref{Fig5}a-f). This suggests heterogeneous psychological profiles within each age group. Our findings suggest that the factors distinguishing adult students who withdraw from those who re-enter exhibit a relatively more homogeneous and largely linearly separable structure, as evidenced by optimal clustering performance—measured by Silhouette~\citep{rousseeuw1987silhouettes} and adjusted rand index (ARI)~\citep{steinley2004ARS}—being achieved with fewer components than in younger groups (Fig.~\ref{Fig5} a,d). Although the visual complexity appeared to differ across groups, these cross-sectional contrasts should not be interpreted as evidence that psychological complexity changes with age.

\begin{figure*}[thb!]
\centering
\includegraphics[width=\linewidth]{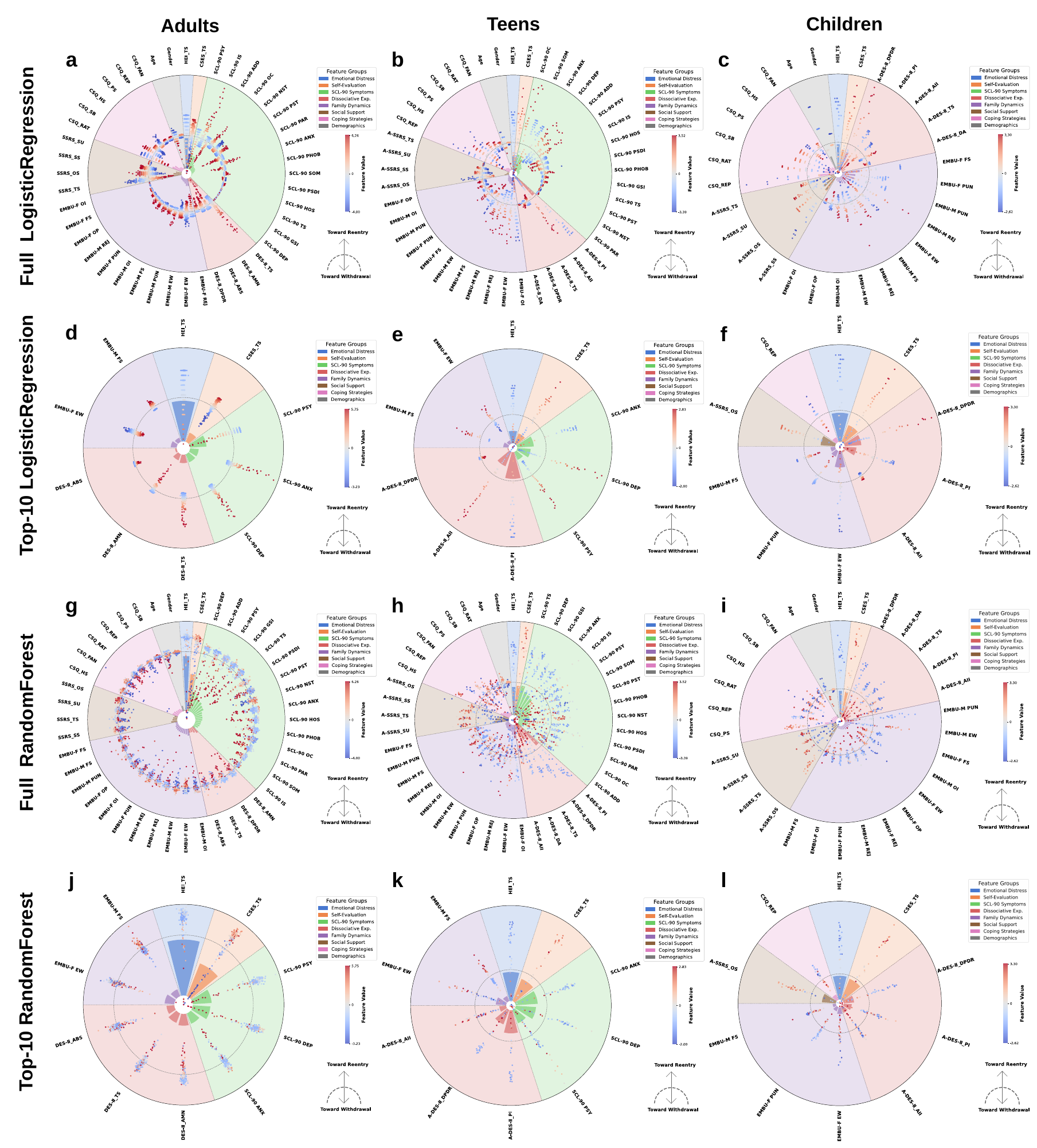}
\setlength{\abovecaptionskip}{0pt}
\setlength{\belowcaptionskip}{-10pt}
\caption{SHAP attribution for the Full and Top-10 logistic regression and random forest models. The plot illustrates the contribution of each feature to the model’s output. Positive SHAP values (extending outwards) indicate a contribution toward a lower risk of withdrawal, while negative values (extending inwards) contribute toward a higher risk. The color of each point reflects the feature’s original value (red for high, blue for low). The inner bars represent the mean absolute SHAP value over all samples and all runs, signifying each feature’s overall importance.}

\label{Fig6}
\end{figure*}

To dissect these complex, age-stratified profiles, we employed SHAP (Shapley Additive Explanations) analysis~\citep{NIPS2017shap}, which shows that while emotional distress (HEI\_TS) and self-evaluation (CSES\_TS) have high overall importance across all models (Fig.~\ref{Fig6}), the nature of their influence varies between age groups. For instance, while the impact of self-evaluation (CSES\_TS) is often balanced around zero in adult models (Fig.~\ref{Fig6}a, d, j), its effects become highly polarized in younger groups. In these groups, there is a distinct distribution toward positive SHAP values, suggesting {a stronger association with model predictions of reentry status} in teenagers (Fig.~\ref{Fig6}b, e, h, k) and children (Fig.~\ref{Fig6}c, f, i, l). These patterns indicate age-stratified heterogeneity in model attribution but do not establish that self-evaluation has a stronger causal effect in younger participants.
Furthermore, this age-stratified analysis uncovers complex, non-monotonic relationships that a single, aggregated model would obscure. A compelling example is the model-specific attribution pattern of parental emotional warmth. For teenagers, feature attributions linked lower paternal warmth combined with higher maternal warmth to a higher predicted probability of withdrawal status. Notably, this association appeared to reverse for child and adult models, highlighting a complex, model-dependent pattern that may warrant further investigation beyond the present SHAP analysis. This pattern is consistently observed in all full-feature models (LR and RF; Fig.~\ref{Fig6}a-c, g-i). Particularly, in the Top-10 models, only paternal warmth (EMBU-F EW) remained among the predictors, and it largely preserves the same pattern observed in the full-feature models (Fig.~\ref{Fig6}d, e, f, k, l), except in the adult RF model, where it is less apparent (Fig.~\ref{Fig6}j). Its differing model contributions across age groups--from an association with reentry classification in children to an association with withdrawal classification in adolescents, with little apparent contribution in adults--underscore the importance of age-specific modeling to capture age-specific differences in predictive associations and model contributions.

While SHAP provides invaluable insights into the model's internal decision-making process, its utility in a clinical context is inherently limited. This is because SHAP values are model-centric; they explain a feature's contribution to the prediction score but lack a normative, data-driven context. A clinician needs to know not just that a high score on a feature influenced the prediction, but whether that score is clinically unusual—for instance, how it compares to the distributions of both {reentry and withdrawal reference groups}. Essentially, SHAP answers "How did the model decide?" but not the complementary question: "How does this individual's psychological profile deviate from {cohort-referenced} patterns?"

\subsection{From group-level patterns to individualized anomaly detection}
\begin{figure}[htbp]
\centering
\includegraphics[width=0.96\linewidth]{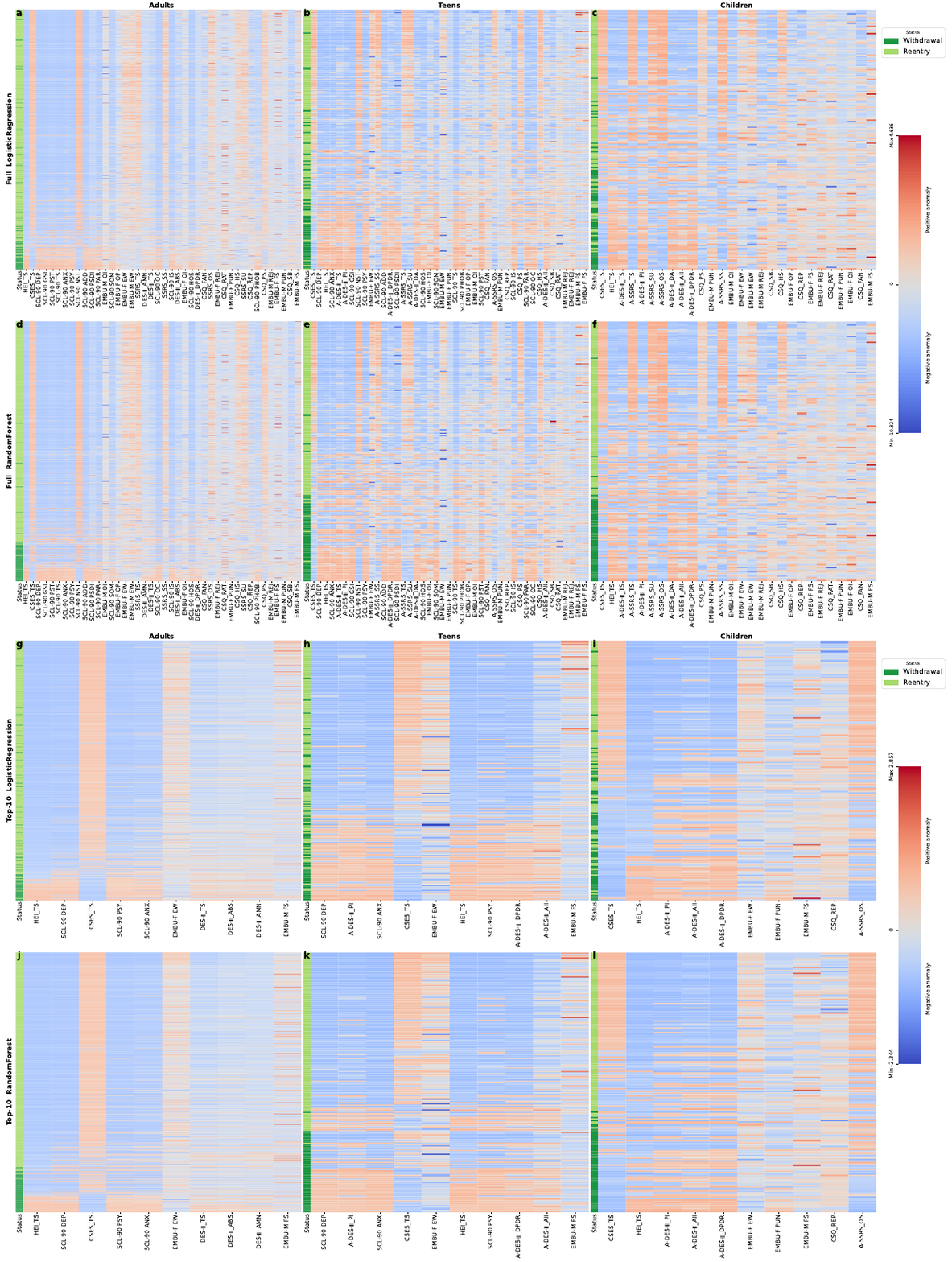}
\setlength{\abovecaptionskip}{-2pt}
\caption{Feature-level KDE deviations relative to empirical withdrawal- and reentry-conditioned distributions. Cell colors indicate whether a feature value falls within the overlapping interval between the reference distributions, or deviates significantly classified as a positive anomaly (above 95\% of the higher-valued group) or a negative anomaly (below 5\% of the lower-valued group). The first column indicates sample status, while the remaining columns represent features ordered from left to right by decreasing importance derived from RandomForest model. Rows are sorted by increasing predicted risk of school withdrawal based on the corresponding model. a-f. Full model result. g-l. Top-10 model result.}
\label{Fig7}
\end{figure}

To extend group-level findings toward participant-level interpretation, we developed a Kernel Density Estimation (KDE) framework that characterizes each observed feature value relative to withdrawal- and reentry-conditioned reference distributions. The resulting heatmaps (Fig.~\ref{Fig7}) provide signed, feature-level descriptions of whether a participant's psychological measurements are relatively typical, shifted, or unusual with respect to the two observed status groups. 

These heatmaps reveal distinct psychological signatures. For adults, top-ranked features show more aggregated and consistent anomaly patterns compared to the more diffuse profiles in teenagers and children (Fig.~\ref{Fig7}a, d, g, j). These patterns may stem from cohort composition, available measures, or model fitting rather than inherently uniform adult psychological profiles. Across all age groups, family-related factors appeared prominently among the observed anomaly patterns. For instance, in the full-feature models, maternal emotional factors (EMBU-M OI/EW) are strong contributors to negative anomalies in adults and teenagers (Fig.~\ref{Fig7}a, b, d, e), while paternal or maternal favoritism (EMBU-F/M FS) is linked to positive extremes, especially in children (Fig.~\ref{Fig7}c, f).  Participants in the reentry group also tended to occupy higher regions of the paternal and maternal emotional-warmth (EMBU-F/M EW) reference distributions than those in the withdrawal group (Fig.~\ref{Fig7}b, c, e, f). These patterns indicate systematic differences in the distributions of perceived parental warmth, but they do not establish a causal protective effect. They provide cohort-referenced context for the corresponding model attributions shown in Fig.~\ref{Fig6}.

The clearer gradient observed in several Top-10 profiles (Fig.~\ref{Fig7}g-l) suggests that feature selection concentrated status-related deviations into a smaller set of dimensions. This concentration may help account for why the parsimonious Top-10 models retained, and in some configurations modestly improved upon, the performance of the full-feature models (Fig.~\ref{Fig7}a-f). More broadly, these profiles question the usefulness of assuming a single neutral reference point for the selected psychological measures. The reentry-conditioned distributions were not necessarily centered on an assumed scale midpoint, indicating that individual values may be more informatively interpreted relative to empirically estimated, group-conditioned distributions.

\begin{figure}[htbp]
\centering
\includegraphics[width=\linewidth]{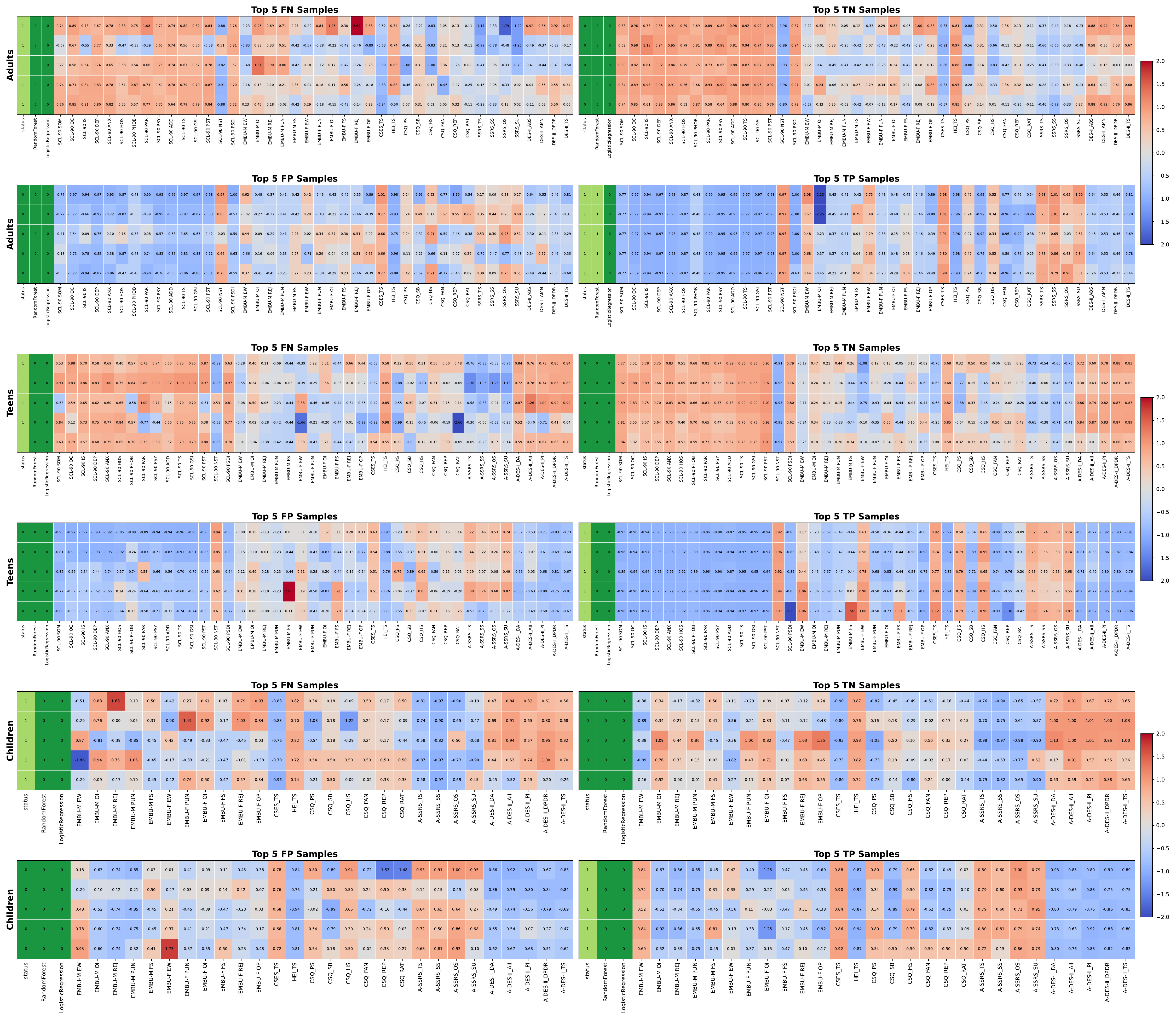}
\setlength{\abovecaptionskip}{-10pt}
\setlength{\belowcaptionskip}{-10pt}
\caption{The largest discrepancies between recorded schooling-status labels and predictions from the Full RandomForest model, with LogisticRegression results provided for comparison. Within each group, the subplots are arranged from left to right, top to bottom, and display the top 5 cases for each category: false negatives (FN), true negatives (TN), false positives (FP), and true positives (TP). Figures in cells illustrate the corresponding sample’s feature deviations using the same quantization method described in Fig. 7. Top two rows: adult group, middle two rows: teenager group and bottom two rows: child group.}
\label{Fig8}
\end{figure}

The KDE framework also offered a useful perspective on model prediction--label disagreement. When examining the misclassified samples in each group (Fig.~\ref{Fig8}), both false negatives (FN) and false positives (FP) exhibit feature patterns that closely resemble those of true negatives (TN) and true positives (TP), respectively—that is, profile similarity was sometimes more apparent among participants sharing the same predicted status than among those sharing the same recorded status. This finding indicates that the predictions were associated with internally coherent multivariable patterns, but it does not demonstrate that the recorded schooling status was incorrect. Such disagreement may arise from overlapping psychological profiles, model uncertainty, information not captured by the questionnaires, or variability in the original assessment process. KDE can therefore help identify cases that may benefit from contextual or second-opinion review without treating model disagreement as evidence of clinical misclassification.

Independent outer-fold analyses confirmed that direction-aware KDE summaries retained information distinguishing the two recorded schooling-status groups, whereas direction-free absolute deviation captured a different aspect of the profiles. Full quantitative comparisons and sensitivity analyses are provided in the Supplementary Material.

Overall, the KDE framework adds a cohort-referenced layer of interpretation to the predictive system. By combining SHAP-based attribution with KDE-based profile positioning, the framework allows the reviewer to examine both how the model arrived at a prediction and which observed psychological dimensions differ from the relevant reference distributions. This joint interpretation preserves the strengths of model-based explanation while providing an intuitive and reproducible representation of individual psychological profiles for structured review.

\section{Methods}\label{sec11}
\subsection{Data Provenance}
\subsubsection{Participants}

This study was based on a cross-sectional dataset derived from routine clinical psychological assessments conducted at the forensic expertise center of the hospital. The study was conducted in accordance with the ethical standards of the Declaration of Helsinki and relevant national guidelines. Ethical approval was obtained from the Ethics Committee on Biomedical Research, West China Hospital of Sichuan University (Approval No. 2021 Review [1280]) on October 20, 2021, prior to data collection. All participants provided written informed consent before participation. For participants under 18 years of age, written informed consent was obtained from both the participant and a parent or legal guardian.

Between May 2022 and March 2025, student participants ranging from middle school to university were referred for psychological difficulties affecting their school attendance. Although enrolled in numerous middle schools, high schools, and universities within Sichuan Province, participants originated from multiple provinces across China, ensuring a geographically and educationally diverse sample. The samples were predominantly Han ethnicity, with a minority from other ethnic groups, enhancing the demographic diversity and generalizability of the findings.

Eligible participants satisfied all of the following inclusion criteria: they had temporarily withdrawn from school due to psychological issues or had returned to school after a psychological leave; they had been enrolled at their current school for more than six months; they provided voluntary informed consent (with parental consent for minors); they had no severe physical illnesses. Individuals were excluded if they failed to complete the required assessments, if their school withdrawal was primarily for non-psychological reasons, or if they had an organic condition affecting mental health (e.g., a history of traumatic brain injury).

Initially, \textbf{13,074} questionnaires and scales were collected from \textbf{2,393} individuals. Detailed information can be found in the Supplementary Material. After removing incomplete responses during data screening and cleaning, \textbf{9,396} questionnaires and scales from \textbf{1,197} valid participants were included in the final analysis. {Only baseline assessments with complete core psychological measures were included in the analytic dataset.}

Participants were categorized into two groups: School Withdrawal (students who had taken a leave of absence from school due to psychological issues; n = 253, 21.1\% of the sample) and School Reentry (students who had returned to school after a psychological-related leave; n = 944, 78.9\%). The sample was further stratified by age into three groups: the child group ($\text{age} <16$ years, ineligible for SCL-90; n = 180; 63 in School Withdrawal {[35.0\%]}, 117 in School Reentry {[65.0\%]}), the teenage group ($16 \leq \text{age} < 18$ years; n = 217; 68 in School Withdrawal {[31.3\%]}, 149 in School Reentry {[68.7\%]}), and the adult group ($\text{age} \geq 18$ years; n = 800; 122 in School Withdrawal {[15.3\%]}, 678 in School Reentry {[84.7\%]}). This grouping was primarily determined by instrument applicability, but it also approximately reflects developmental stages relevant to psychological assessment. {These counts explicitly reflect the class distribution (Withdrawal vs. Reentry) within each age group used for age-specific model training and evaluation.}

\subsubsection{Assessment Tools and Data Collection}

Participants completed a battery of standardized psychological assessment tools covering multiple dimensions of mental health and related factors. The clinical assessments included psychological symptoms and emotional distress, measured by the 90-item Symptom Checklist-90 (SCL-90)~\citep{derogatis1976scl90mmpi} for broad psychiatric symptomatology, and the 9-item Huaxi Emotional-distress Index (HEI)~\citep{wang2017huaxihei} for recent depression and anxiety levels. Dissociative experiences were assessed using the Dissociative Experiences Scale-II (DES-II)~\citep{bernstein1986dissociationscale} for adults and its adolescent counterpart, the Dissociative Experiences Scale-II-Adolescent (A-DES-II)~\citep{fitzmaurice1995adolescentdissociation}. Non-clinical assessments included coping styles, measured by the 62-item Coping Style Questionnaire (CSQ)~\citep{tang2018depressivesymptoms}, which examines strategies such as problem-solving, self-blame, and avoidance; core self-evaluation, assessed by the 10-item Core Self-Evaluation Scale (CSES)~\citep{gnambs2024corese}, which measures fundamental self-concept and self-worth; perceived social support, measured by the Social Support Rating Scale (SSRS)~\citep{lin2020stressmediatesuiciderisk} for overall support and its youth version, the Adolescent Social Support Rating Scale (A-SSRS)~\citep{shen2015parentalmigration}; and perceived parenting styles, assessed using the Egna Minnen Beträffande Uppfostran (EMBU)~\citep{perris1980parentalrearing}, which evaluates recalled parenting behaviors from mother and father figures. Together, these instruments provided comprehensive coverage of the students' psychological symptoms, emotional well-being, coping mechanisms, self-perceptions, social support networks, and family environment. Detailed descriptions of each scale are provided in the Supplementary Material under “Description of Psychological Measures and Classification Criteria.”

All questionnaires and scales were administered and collected under the supervision of trained mental health professionals, strictly adhering to the operational guidelines for psychological assessments. Participants completed the surveys on-site using a secure online questionnaire system at the recruiting hospital, with on-site research staff available to clarify items and ensure full understanding. Regarding the applicability of scales, considering that the SCL-90 is primarily suitable for individuals aged 16 and older, it was not administered to participants under 16.

Dedicated data administrators extracted and de-identified the records. To protect participant privacy, all data were de-identified prior to analysis. Each participant was assigned a unique study identification code generated by the clinical data system based on the year of enrollment and an internal sequence number. Identifiable personal information was accessible only to authorized clinical staff and was not included in the research dataset used for analysis. All variables used for model development were derived from a single assessment time point per participant to ensure consistency in feature construction. The modelling scripts apply no imputation because the supplied analytic matrices are complete.

\subsection{Modeling}
We built three models to classify current withdrawal/reentry status, namely, Support Vector Machine (SVM)~\citep{cortes1995SVM}, Logistic Regression~\citep{cox1958LogisticR}, and Random Forest~\citep{breiman2001RF}. To ensure a standardized and reproducible baseline, all models were implemented using the Scikit-learn machine learning library~\citep{pedregosa2011scikit}. We used 5-fold $\times$ 10-repeat stratified outer cross-validation. Within each outer training fold only, all preprocessing, supervised feature selection, 3-fold inner hyperparameter tuning (AUROC criterion), and sigmoid calibration (3-fold internal calibration) were fitted; the outer test fold was never used in these operations. LR tuned $C\in\{0.1,1,10\}$ and class weight $\in\{\mathrm{None},\mathrm{balanced}\}$; RF tuned maximum depth $\in\{\mathrm{None},5\}$ and class weight; SVM tuned $C\in\{0.5,2\}$, gamma=scale, and class weight. Class weighting was evaluated inside the tuning procedure rather than imposed a priori. Withdrawal was treated as the positive class for AUROC, PR-AUC, sensitivity, specificity, and balanced accuracy. Threshold-dependent metrics used a probability threshold of 0.5. Each participant's ten outer-fold probabilities were averaged before participant-level performance estimation. Given that the input features differed across age groups, separate models were trained for each age group: adults (44 features), teenagers (45 features), and children (30 features).

\subsection{Supervised selection of Top-10 features}\label{sup_sel} The Top-10 model is a fold-wise empirical screening model, not a fixed theory-derived instrument. Within every training fold, Huaxi Emotional-distress Index (HEI\_TS) and Core Self-Evaluation (CSES\_TS) were retained as broad pre-specified constructs when available. The remaining candidates were ranked by a standardized LR coefficient magnitude and RF importance computed on that same training fold, with ties resolved by their combined rank. The selector was refitted within each inner training fold and once more on the outer training fold. More details are reported in the Supplementary Material.

\subsection{Exploratory feature reduction}\label{unsup_sel} We applied Principal Component Analysis (PCA)~\citep{pearson1901pca} and Uniform Manifold Approximation and Projection (UMAP)~\citep{mcinnes2018umap} for feature redundancy analysis and visualization. For each method, psychologically assessed features of the two sample groups (withdrawal and reentry) were reduced to between 2 and 10 dimensions, and subsequently projected into a 3-dimensional space for visualization.

To quantitatively assess the quality of the separation between the two groups in the reduced feature space, we computed the Silhouette Score~\citep{rousseeuw1987silhouettes}. The Silhouette Score evaluates how similar each sample is to its own cluster (cohesion) compared to other clusters (separation), which is defined as:

\begin{equation}
s(i) = \frac{d_n(i) - d_a(i)}{\max\{d_a(i), d_n(i)\}},
\end{equation}

where $d_a(i)$ is the average distance between sample $i$ and all other points in the same cluster (intra-cluster distance), and $d_n(i)$ is the minimum average distance between sample $i$ and all points in the nearest different cluster (nearest-cluster distance).

To assess the similarity between the predicted clusters and the ground truth (the withdrawal/reentry labels), we applied the adjusted rand index (ARI)~\citep{steinley2004ARS} after performing k-means~\citep{cover1967knn} (k=2) clustering on the reduced feature space. The ARI ranges from -1 to 1. A score near 1 signifies that the two clusterings are nearly identical. A score near 0 suggests the agreement is what would be expected by random chance, and a negative score indicates the clusterings agree less than what would be expected by chance.

The ARI is calculated through:

\begin{equation}
\text{ARI} = \frac{
    \sum_{ij} \binom{n_{ij}}{2} 
    - \left[ \sum_i \binom{a_i}{2} \sum_j \binom{b_j}{2} \middle/ \binom{n}{2} \right]
}{
    \frac{1}{2} \left[ \sum_i \binom{a_i}{2} + \sum_j \binom{b_j}{2} \right]
    - \left[ \sum_i \binom{a_i}{2} \sum_j \binom{b_j}{2} \middle/ \binom{n}{2} \right].
}
\end{equation}

$\binom{n_{ij}}{2} $ represents the combinations of choosing two items from both cluster $U_i$ and $V_j$. $a_i$ is the total number of data points in cluster $U_i$. $b_j$ is the total number of data points in cluster $V_j$.

\subsection{Quantifying distribution-based feature anomaly}
\subsubsection{Cohort-referenced KDE construction and validation}
In each outer training fold, a withdrawal reference cohort comprised observed withdrawal cases with low $p(\mathrm{reentry})\leq0.3$ from both LR and RF; a reentry reference cohort comprised observed reentry cases with high $p(\mathrm{reentry})\geq0.7$. When fewer than ten eligible cases were available, the procedure selected the ten most extreme eligible cases in the correct score direction, then expanded to twenty or to the available class if required. 

The KDE procedure was evaluated in repeated 5-fold outer validation. Within each outer split, the reference cohorts, KDEs, quantile bounds, and aggregation parameters were estimated using the training fold only and then applied to held-out participants. We compared direction-free, direction-aware, density-ratio, LR-weighted, Mahalanobis, and analytical linear-SHAP reference summaries. Full quantitative results, bootstrap percentile reference intervals, reference-cohort provenance, and threshold, minimum-size, and bandwidth sensitivity analyses are reported in the Supplementary Material.

KDE and SHAP serve complementary purposes: SHAP attributes model predictions, whereas KDE positions observed feature values within empirical reference distributions. Mean absolute anomaly was more informative for flagging model errors (AUROC 0.630, 0.667, and 0.627), while the directional log-ratio primarily discriminated current status. In the Supplementary Information, we therefore report the summaries according to their intended use, together with cohort-selection and threshold/bandwidth sensitivity analyses, rather than treating any method as universally superior.

\subsubsection{Estimating feature distributions via KDE}
To robustly estimate the distribution of each feature within the reference groups, we applied Kernel Density Estimation (KDE). Unlike parametric methods that assume a specific distributional form (e.g., Gaussian), KDE provides a non-parametric estimation that adapts to the actual data distribution. Given a feature vector, the \texttt{gaussian\_kde} function from \texttt{scipy.stats} was used to construct a smooth probability density function (PDF). Padding was added to extend the domain beyond the data range to avoid edge effects.

\subsubsection{Non-parametric quantile estimation}
To estimate quantiles (specifically the 5th and 95th percentiles), we numerically integrated the KDE to approximate its cumulative distribution function (CDF). For a given quantile level \( q \), the target quantile value \( x_q \) was obtained by solving:
$\int_{x_{\min}}^{x_q} f(x)\,dx = q,$
where \( f(x) \) is the estimated KDE, and \( x_{\min} \) is the minimum of the extended data domain. The root of this equation was found using the bisection method. If the KDE-based method failed (e.g., due to sparse data), a fallback to empirical quantiles was applied.

\subsubsection{Anomaly quantification via percentile reference intervals}
After computing the 5th and 95th percentiles for each feature in both reference groups, we defined three anomaly levels for any new observation:
\begin{itemize}
  \item \textbf{Low anomaly} {The value lies in the intersection of the two 5th–95th percentile reference intervals.}
  \item \textbf{Medium anomaly} {The value lies in the union of the intervals but outside their intersection.}
  \item \textbf{High anomaly} {The value lies below the lower endpoint of the union or above its upper endpoint.}
\end{itemize}
A detailed illustration is provided in the supplementary material.

\subsubsection{Signed anomaly scoring}
To provide a continuous and interpretable anomaly score, we designed a signed scoring function that maps each feature value to a real number:
\begin{itemize}
  \item Values within the overlap region are scaled to fall in the range \([-0.5, 0.5]\), where 0 indicates the center of the overlap.
  \item Values outside the overlap but within the union range are mapped to \([-1, -0.5)\) or \((0.5, 1]\), indicating moderate deviation.
  \item Values outside both groups' bounds are scaled beyond \(|1|\), reflecting high anomaly. Depending on the direction the value falls, values below the lower bound are assigned negative while those above higher bound are positive.
\end{itemize}

This scoring enables nuanced downstream analyses, preserving the direction and magnitude of deviations relative to both reference distributions.

\section{Discussion}\label{sec12}
Unlike prior studies, we develop an interpretable machine learning framework that uses comprehensive psychological data to classify school withdrawal and reentry status. Whereas prior computational approaches
have largely focused on mental health~\citep{herbert2021mentalhealth}
or academic data~\citep{golino2014predicting}, and traditional psychological assessments often lack scalability, our work integrates the strengths of both domains. The models demonstrated moderate discriminatory ability under leakage-free repeated nested cross-validation and revealed distinct, age-stratified patterns in the psychological information associated with current withdrawal and reentry status. These results support the value of jointly considering symptoms, self-evaluation, family relationships, and social context, while not implying that the models constitute stand-alone diagnostic tools, general-population screeners, or predictors of future withdrawal.

The model-derived profiles differed across the three sampled age groups. Among children, diminished self-evaluation was one of the most prominent predictors, aligning with frustration--self-esteem models in which academic struggles may be associated with reduced self-worth~\citep{finn1989withdrawing}. Among teenagers, the predictive profile was more broadly distributed across internalizing symptoms and other psychological and contextual domains. Depression was a prominent component of this profile, consistent with evidence that amotivation and anhedonia may interfere with academic functioning~\citep{dupere2018depressionsymptomdropout}. Among adults, predictive importance was more concentrated around emotional-distress measures, including depression- and anxiety-related symptoms~\citep{eisenberg2007depressionanxietysuicidality}. Together, these findings suggest age-specific differences in the psychological organization of withdrawal and reentry status. Nevertheless, because this study relies on cross-sectional data across distinct participant cohorts with non-identical assessment batteries, these differences cannot be construed as within-person developmental shifts or progressive profile transitions.

Across the three age groups, parental emotional warmth repeatedly
appeared among the influential model features, highlighting the relevance of perceived family relationships to the multivariable profiles associated with school-attendance status. Higher parental warmth was generally more characteristic of the reentry reference profiles, but this association does not establish a causal protective effect. {The data further indicate that associations between perceived family relationships and schooling status—particularly the differential impact of maternal versus paternal measures—vary substantially across age cohorts and model specifications.} While developmental and attachment theories offer useful frameworks for interpreting these differences, longitudinal data are needed to confirm whether parental influences actually change over  time~\citep{seiffgekrenke2008developmentaltasks,bretherton1992attachment,
suizzo2016fatherswarmth,silverstein1997intergenerational}.

These findings indicate that schooling-status-related psychological profiles are heterogeneous and poorly captured by a monolithic profile. To address this complexity, our framework pairs predictive feature attribution via SHAP \citep{NIPS2017shap} with cohort-referenced Kernel Density Estimation (KDE). While SHAP delineates model-level feature importance, KDE contextualizes raw scores relative to status-conditioned distributions (e.g., withdrawal vs. reentry), offering an intuitive representation for non-technical specialists. Informed by principles of normative modeling \citep{marquand2019mentaldisorders}, this stratified framing helps account for developmental differences across age groups without imposing rigid universal cutoffs. Crucially, because these distributions represent empirical sample references rather than validated clinical norms---and because reference assignment draws on classifier probabilities---the KDE output is designed to complement expert review by flagging atypical cases, not to provide independent clinical validation or adjust diagnostic thresholds (e.g., for age-sensitive measures such as the HEI; \citealp{wang2017huaxihei}).

We acknowledge several limitations in this work. First, the data originate from a single clinical center in China, which may lead to context-dependent model weights. However, several factors mitigate this limitation and enhance the representativeness of our findings: our participants originated from numerous provinces across China, providing significant geographic and cultural diversity. Second, while the overall framework is generalizable, the specific model requires cautious interpretation before being applied to different populations. Third, given the class imbalance between withdrawal and reentry groups, raw accuracy should be interpreted with caution, as it can be dominated by the majority class. Model performance is therefore interpreted as evidence of moderate discriminatory information about current schooling status within this referral cohort, rather than as evidence of a validated screening or diagnostic instrument. Finally, the study's cross-sectional design means it classifies current status rather than forecasting future risk. Future work must therefore include longitudinal studies to build true prognostic models, as well as external validation across different sites and cultures. Accordingly, caution is warranted when generalizing the model beyond similar populations, even though the overall framework can be adapted to other settings with appropriate recalibration.

In summary, this study presents a standardized, reproducible framework for analyzing questionnaire-derived psychological measures associated with school withdrawal and reentry status. By integrating the predictive power of machine learning with a {cohort-referenced} KDE-based interpretability framework, the proposed approach renders model attributions and empirical reference distributions explicit for contextual review. This integration demonstrates the feasibility of characterizing psychological heterogeneity across both cohort and individual levels in a scalable, transparent manner. While external, prospective, and multi-center validation remains necessary, this methodology offers a structured, data-driven tool to help educational and mental health systems identify atypical student profiles and inform targeted support.

\backmatter

\bmhead{Supplementary information}
Supplementary Information includes abbreviations, questionnaire sample sizes, KDE reference-cohort provenance, class composition, calibration results, quantitative KDE validation and {detailed confidence intervals for all metrics reported as point estimates in main Table~\ref{tab:perf}} (Supplementary Tables~1--7). It also provides calibration, SHAP, KDE comparison and sensitivity, psychological-indicator, decision-tree, and directional-anomaly figures (Supplementary Figures~1--9), together with detailed descriptions and scoring criteria for all psychological measures.

\bmhead{Informed consent statement}
All participants provided written informed consent before participation. Participants aged 18 years or older signed the consent form themselves after being fully informed of the study’s purpose, procedures, and potential risks. For participants under 18 years of age, written informed consent was obtained from both the participant and their legal guardian, with the guardian present during the consent process. All consent procedures were conducted in person at West China Hospital of Sichuan University, under the supervision of trained research staff, between May 2022 and March 2025.
The Ethical Approval Document was issued after the committee had checked the informed consent statements.

\bmhead{Conflict of interest}
The authors have no competing interests.

\bmhead{Data and code availability}
The data and code supporting this study are currently not publicly available. Once released, they will be accessible through a repository, with the corresponding link provided in the final peer-reviewed publication.

\bibliography{sn-bibliography}

\end{document}